\documentclass[11pt]{article}
\usepackage{amsmath,amssymb,amsthm,mathrsfs}
\usepackage{array}
\usepackage{graphicx,psfrag,epsf}
\usepackage{multirow}
\usepackage{multicol}
\usepackage{multirow}
\usepackage{booktabs}
\usepackage{natbib}
\usepackage{appendix}
\usepackage{float}
\usepackage[colorlinks,citecolor=blue,linkcolor=blue,urlcolor=blue]{hyperref}

\graphicspath{{figures/}}

\newtheorem{theorem}{Theorem}
\newtheorem{lemma}{Lemma}
\newtheorem{definition}{Definition}
\newtheorem{corollary}{Corollary}
\newtheorem{remark}{Remark}
\newtheorem{condition}{Condition}

\newcommand{\bbeta}{\boldsymbol{\beta}}
\newcommand{\balpha}{\boldsymbol{\alpha}}
\newcommand{\btheta}{\boldsymbol{\theta}}

\begin{document}

\title{A nearly minimax optimal method for testing a large number of composite null hypotheses}

\author{Yaowu Liu\thanks{School of Statistics and Data Science, Southwestern University of Finance and Economics, Chengdu, Sichuan, 611130, China.} \; and \; Xihong Lin\thanks{Department of Biostatistics, Harvard T.H. Chan School of Public Health, and Department of Statistics, Harvard University, Boston, MA 02115, USA. Correspondence: \href{mailto:xlin@hsph.harvard.edu}{xlin@hsph.harvard.edu}.}}

\date{}

\maketitle
\thispagestyle{empty}
\baselineskip=20pt

\begin{abstract}
Testing a large number of composite null hypotheses arises in many large-scale biomedical and genomic studies, including causal mediation, replication, and pleiotropy analyses. Traditional methods are often overly conservative, leading to substantial power loss. While recent approaches have improved performance, it remains challenging to simultaneously ensure type I error control, high power, and computational scalability. In this work, we propose an empirical Bayes method for large-scale composite null testing. {A key component of our approach is a novel estimator of the type I error for the composite null hypothesis, for which we establish two minimax optimality properties. These properties provide theoretical support for type I error control and reduced conservativeness, thereby improving statistical power. We use the proposed type I error estimator to construct an estimator of the false discovery rate (FDR) for each fixed rejection region and prove that the resulting procedure asymptotically controls the FDR.} We term our method the Minimax Optimal Test for Composite Nulls (MOTCON). The proposed method is also computationally efficient and scales readily to millions of hypotheses. We demonstrate the effectiveness and practical utility of the proposed method through extensive simulations and a multi-ancestry replication analysis.
\end{abstract}

\noindent\textbf{Keywords:} Composite null; Empirical Bayes; False discovery rate; Replication analysis; Type I error estimator.

\pagestyle{plain}

\section{Introduction}\label{Sec:1}

In recent years, the problem of testing composite null hypotheses has gained increasing attention due to its broad applicability in various scientific analyses. {An important form of composite null testing arises when the null hypothesis is the union of $K$ individual null hypotheses, so that the alternative requires all $K$ individual null hypotheses to be false.}

This statistical problem arises in several important applications, notably mediation analysis~\citep{barfield2017testing,liu2022large}, replication analysis~\citep{heller2014replicability,wang2022detecting}, and pleiotropy analysis~\citep{sun2024testing}. These three types of analyses are widely used in biomedical and genetic research to draw inference from complex data. Mediation analysis~\citep{barfield2017testing} aims to understand the causal mechanism by which an exposure influences an outcome through an intermediate variable (mediator); testing here involves assessing both the exposure-mediator and mediator-outcome effects, resulting in two individual hypotheses (i.e., $K$ = 2). In replication analysis~\citep{heller2014replicability}, the objective is to determine whether a scientific finding can be consistently observed across multiple independent studies. In this setting, $K$ represents the number of studies, and  each individual hypothesis tests whether the effect exists in a particular study. The composite null tests whether the effect is replicable in all $K$ studies.  Pleiotropy analysis, often used in genetic research, investigates whether a single nucleotide polymorphism (SNP) is associated with multiple phenotypes \citep{solovieff2013pleiotropy}; here, $K$ denotes the number of phenotypes, with each hypothesis concerning an association between the SNP and a specific phenotype.

Despite their differences in context, these analyses share a common inferential goal: to evaluate a composite null hypothesis, which is rejected only when all individual null hypotheses are simultaneously false \citep{sun2024testing}. Moreover, in genome-wide studies, such analyses typically involve testing a large number of composite null hypotheses simultaneously. For instance, when DNA methylation CpG sites serve as mediators,  mediation analysis  involves testing the mediation effects of hundreds of thousands of CpG sites across the genome on the association between an exposure and a health outcome ~\citep{wu2014reversing}. In replication analysis, when each finding pertains to the association between a SNP and a phenotype, millions of SNPs are often evaluated in a genome-wide scan~\citep{visscher201710} in discovery and replication datasets. This large-scale setting introduces substantial statistical and computational challenges, particularly in controlling type I error (e.g., the false discovery rate), maintaining adequate statistical power, and ensuring computational scalability.

It is well known that traditional methods, such as Sobel's test~\citep{sobel1982asymptotic} and joint significant test~\citep{mackinnon2002comparison}, tend to be overly conservative in large-scale composite null testing problems, resulting in substantial loss of power~\citep{barfield2017testing,liu2022large}. In response to this limitation, a number of more refined approaches have been developed in recent years.
In particular, several methods have been proposed specifically for mediation analysis \citep{huang2019genome,liu2022large,dai2022multiple,he2023adaptive,liu2025simple}, aiming to improve power while maintaining type I error control. See \cite{yang2024causal} for a review. However, these methods are designed exclusively for the mediation setting where $K = 2$, and are not directly applicable when $K > 2$.

In this work, we aim to address the composite null testing problem under the general setting with $K \geq 2$. For replication analysis,~\cite{heller2014replicability} proposed an empirical Bayes method based on local false discovery rates, which does accommodate general $K$. However, subsequent studies~\citep[e.g.,][]{wang2022detecting,sun2024testing}, as well as our own simulations, suggest that this method may not provide reliable type I error control in some scenarios. Recently,~\cite{sun2024testing} developed a method based on a conditionally symmetric multidimensional Gaussian mixture. While this approach can maintain type I error control, it becomes computationally intensive when $K \geq 3$, largely due to the slow convergence of the Expectation-Maximization (EM) algorithm, which limits its scalability in applications involving a large number of composite hypotheses (see computation time in Section~\ref{Subsec:compu}). ~\cite{wang2022detecting} proposed an adaptive filtering procedure that is both computationally efficient and capable of controlling the type I error. While less conservative than the traditional methods, this approach still tends to be conservative and yields type I error rates that are noticeably below the nominal level, potentially leading to reduced power in certain scenarios. { Another filtering-based approach was proposed by~\cite{dickhaus2026procedure} by filtering Fisher-based $p$-values and adjusting them for selection.}

In this paper, we propose the Minimax Optimal Test for Composite Nulls (MOTCON) that aims to improve statistical power over existing approaches, while maintaining type I error control and computational scalability.  We begin by formulating the large-scale composite null testing problem within an empirical Bayes framework. Under a traditional null hypothesis, which often specifies a point null, the distribution of a test statistic is relatively easy to derive. In contrast, under a composite null, characterizing this distribution is often challenging \citep{liu2022large}.
The idea of our method is not to estimate the distribution of a test statistic but to directly estimate the type I error of the composite null hypothesis.  {Specifically, motivated by theoretical insights, we construct a novel type I error estimator with a simple analytic form.} 

We use the proposed type I error estimator to construct an estimator of the FDR for each fixed rejection region and {select a rejection threshold based on the estimated FDR.} We show that the resulting procedure asymptotically controls the FDR. Here, the asymptotic regime refers to the number of tests (i.e., composite hypotheses) $N$ tending to infinity, which is well-suited for the large-scale analyses discussed earlier, where $N$ can reach into millions. {While FDR control is essential, such a guarantee alone does not characterize the conservativeness of a procedure or the resulting loss of power. More importantly, we establish two minimax properties of the proposed estimators that address this issue. These results characterize fundamental limits on reducing conservativeness and show how closely the proposed estimators approach, or attain, those limits within the corresponding classes. They thus provide a theoretical foundation for limiting unnecessary conservativeness, with implications for statistical power. In addition, the resulting procedure is computationally efficient and highly scalable.} As shown in Section~\ref{Subsec:compu}, for instance, our method only takes several seconds even when $N = 1,000,000$ and $K=4$.

{The formulation considered above is a special case of partial conjunction testing~\citep{friston2005conjunction,benjamini2008screening}, where the alternative requires at least $L$ of the $K$ individual null hypotheses to be false, for a specified $2\leq L\leq K$. We further extend our method to this more general setting and establish corresponding optimality properties and asymptotic FDR control under suitable conditions.}

The rest of the paper is organized as follows. Section~\ref{Sec:setup} presents the statistical setup of testing a large number of composite null hypotheses from an empirical Bayes perspective. Section~\ref{Sec:method} introduces the proposed method, and Section~\ref{Sec:theory} {establishes two minimax properties of the proposed estimators as well as asymptotic FDR control of the resulting procedure.}
{Section~\ref{Sec:partial:conjunction} extends the method and its theoretical guarantees to partial conjunction testing.}
 In Section~\ref{Sec:simu}, extensive simulation studies are conducted to compare our method with the existing approaches in terms of FDR control, power and computational efficiency. In Section~\ref{Sec:realdata}, we apply our method to a multi-ancestry replication analysis {using summary statistics from the Global Lipids Genetics Consortium (GLGC)} to demonstrate its practical utility.  All the
technical proofs and some additional simulation results are given in the supplementary materials.

\section{The problem formulation}\label{Sec:setup}

\subsection{Representative applications of composite null testing}\label{Secsub:2:1}

Before presenting the general formulation of composite null testing, we first briefly describe three representative application examples, including mediation analysis, replication analysis, and pleiotropy analysis, to provide concrete motivation.  

\textbf{Mediation analysis.} The goal of mediation analysis is to assess whether the effect of an exposure (or treatment) $X$ on an outcome $Y$ is transmitted through an intermediate variable $M$, referred to as a mediator. For example, $X$ may represent smoking status, $M$ a DNA methylation level at a specific CpG site, and $Y$ the lung function measure, e.g., FEV1. A commonly used formulation is based on the models
$Y = \beta M + \beta_X X + \bbeta_C^\top \mathbf{C}+\varepsilon_Y$ and $M = \alpha X + \balpha_C^\top \mathbf{C} + \varepsilon_M$~\citep{barfield2017testing,liu2022large},
where $\mathbf{C}$ denotes a vector of  covariates, $\varepsilon_Y$ and $\varepsilon_M$ are random errors.
Here, $\alpha$ characterizes the effect of $X$ on the mediator $M$, while $\beta$ represents the effect of the mediator on the outcome $Y$, conditional on $X$. Assuming there is no unmeasured confounder, the mediation (indirect) effect is  quantified by the product $\alpha\beta$ \citep{vanderweele2015explanation}. Testing for a mediation effect corresponds to testing the null hypothesis
$\mathbb{H}_0$ that $\alpha\beta = 0$, which is composite since it holds whenever $\alpha = 0$ or $\beta = 0$. Consequently, the composite null $\mathbb{H}_0$ is the union of $K=2$ individual null hypotheses, i.e., $H_{1,0}^{\text{ind}}$ that $\alpha = 0$ and $H_{2,0}^{\text{ind}}$ that $\beta = 0$. Let $T_k$ denote the test statistic for $H_{k,0}^{\mathrm{ind}}$, $k=1,2$. Under standard regularity conditions, $T_1$ and $T_2$ are asymptotically normal and mutually independent~\citep{barfield2017testing,dai2022multiple}.

In modern biomedical studies, mediation analysis is often performed at scale, where a large number of candidate mediators are examined simultaneously. For instance, epigenome studies routinely measure DNA methylation levels at hundreds of thousands or even millions of CpG sites across the genome,  and test whether each CpG site is a  mediator between the exposure-outcome association~\citep{liu2022large}. This results in a large collection of composite null hypotheses $\mathbb{H}_{0j}$ that $\alpha_j \beta_j = 0$, $j = 1, \ldots, N$, for which appropriate multiple testing procedures are also needed to control overall error rates.

\textbf{Replication analysis.} Replication analysis concerns assessing whether a scientific finding observed in one study can be consistently reproduced in other independent studies~\citep{heller2014replicability}. As an illustrative example, the real data application in this paper focuses on multi-ancestry replication analysis in genetic association studies. Specifically, we examine whether the association between a genetic variant and an outcome {replicates across all $K=5$ ancestry groups}. The variant may correspond to a Single Nucleotide Polymorphism (SNP), a gene, or another genomic construct. Let $T_k$ denote the association test statistic in ancestry group $k$. For SNP-level analyses, $T_k$ may be a $z$-statistic from a single-variant regression model, whereas for gene-level analyses it may be a set-based statistic such as SKAT~\citep{wu2011rare}, whose null distribution is a mixture of chi-square distributions. Replication can be formulated as testing a composite null that at least one group shows no association. Specifically, we test $\mathbb{H}_0 = \bigcup_{k=1}^K H_{k,0}^{\mathrm{ind}}$ against the alternative that the association is present in all groups, where $H_{k,0}^{\mathrm{ind}}$ states that there is no association in group $k$. Replication studies in genome-wide association studies (GWAS) are typically conducted in a large-scale regime. Modern GWAS datasets contain millions of SNPs or tens of thousands of genes, leading to testing a large number of composite null hypotheses.

\textbf{Pleiotropy analysis.} Pleiotropy studies aim to determine whether a genetic variant influences multiple traits simultaneously \citep{solovieff2013pleiotropy, sun2024testing}. For example, a SNP may be associated with several cardiometabolic traits such as body mass index, blood pressure, and cholesterol levels. The goal is to assess whether the variant has nonzero effects on all traits under consideration. This can be expressed as the composite null hypothesis $\mathbb{H}_0 = \bigcup_{k=1}^K H_{k,0}^{\mathrm{ind}}$, where $H_{k,0}^{\mathrm{ind}}$ states that the SNP has no effect on trait $k$, $k=1,\ldots,K$. Here the composite null represents the absence of association with at least one trait.

\subsection{Notation for a single composite null hypothesis}\label{Subsec:notation}

We first introduce the notation for a single composite null hypothesis.
Consider testing $K$ individual hypotheses. Let $H_{k,0}^{\text{ind}}$ and $H_{k,a}^{\text{ind}}$ denote the null and alternative hypotheses for the $k$-th test, respectively, where $k = 1,2,\cdots,K$. 
Based on the truth or falsity of the $K$ individual null hypotheses, there are $2^K$ possible configurations about the hypotheses, denoted by $H_b$ for $b = 0,1,\cdots, 2^{K}-1$.
Let $(i_1,i_2,\cdots, i_K)$ be the binary expression of the integer $b$, where $i_k = 0$ means that $H_{k,0}^{\text{ind}}$ is true and $i_k = 1$ indicates that $H_{k,a}^{\text{ind}}$ is true. For instance, when there are $K=3$ individual hypotheses, the total number of possible configurations is $2^3 = 8$. The configuration $H_6$ corresponds to the case where the first and second null hypotheses are false while the third null hypothesis is true, since the binary expression of $6$ is $(1,1,0)$.

{As in \citet{sun2024testing}, we first consider an important form of composite null hypothesis that arises in many applications, $\mathbb{H}_0 = \bigcup_{b=0}^{2^K-2} H_b$, which holds unless all individual alternatives are simultaneously true. This corresponds to the special case $L=K$ of partial conjunction testing; the general case $2\leq L\leq K$ is considered in Section~\ref{Sec:partial:conjunction}.}
The alternative hypothesis corresponding to $\mathbb{H}_0$ is denoted by $\mathbb{H}_a = H_b$ with $b = 2^{K}-1$. In mediation analysis, $\mathbb{H}_a$ means that both the exposure-mediator and mediator-outcome effects are nonzero, i.e., the presence of a mediation effect. In replication analysis, it indicates that the finding is consistently observed across all $K$ studies.


 Let $p_k$ be the p-value for the $k$-th hypothesis, where $k = 1,2,\cdots,K$. Our setup directly starts from the summary-level p-values, which could be obtained from various tests in different applications as mentioned in Section~\ref{Secsub:2:1}. Let $\mathcal {F}_{k,b}$ represent the distribution of $p_k$ in the configuration $H_b$. If $i_k = 0$ (i.e., the $k$-th null hypothesis is true), we have $\mathcal {F}_{k,b} = \mathcal {U}$, where $\mathcal {U}$ denotes the uniform distribution between 0 and 1. If $i_k = 1$ (i.e., the $k$-th alternative hypothesis is true), we require that $\mathcal {F}_{k,b}$ is continuous and stochastically smaller than $\mathcal {U}$, i.e., $\mathcal {F}_{k,b} \prec \mathcal {U}$,  meaning that under the distribution $\mathcal {F}_{k,b}$, $Pr(p_k \le t) \ge t$ for any $t \in (0,1)$.
 This requirement is satisfied by the p-values of most commonly used tests.
 In mediation and replication analyses, the individual p-values $p_k$'s are independent, while in pleiotropy analyses conducted using different samples for each phenotype, $p_k$'s are also independent~\citep{sun2024testing}.   Then, in any configuration $H_b$, the distribution of the p-value vector $(p_1, p_2, \cdots, p_K)$ is a product of $K$ distributions, i.e., $\mathcal {F}_{1,b} \times \mathcal {F}_{2,b} \times \cdots \times \mathcal {F}_{K,b}$.

We use a cutoff value $0 < \varepsilon < 1$ to divide the $K$-dimensional unit cube $[0,1]^K$ into several regions. For any $j = 0,1,\cdots, K$, define the region
\begin{equation}\label{eq:region}
    R_{j,\varepsilon} = \{ (p_1, p_2, \cdots, p_K) \in [0,1]^K :  \sum_{k=1}^K I (p_k \leq \varepsilon ) = j \},
\end{equation}

where $I(\cdot)$ denotes an indicator function. The region $R_{j,\varepsilon}$ corresponds to the situation in which exactly $j$ individual p-values in the vector $(p_1, p_2, \cdots, p_K)$ are less than or equal to $\varepsilon$. To test the composite null $\mathbb{H}_0$, it is common to use $R_{K,\varepsilon}$ as the rejection region~\citep{wang2022detecting,sun2024testing}, where all the individual p-values fall below the cutoff $\varepsilon$, indicating evidence against $\mathbb{H}_0$. The rejection region can be equivalently expressed as $R_{K,\varepsilon} = \{p_{\text{max}}\leq \varepsilon\}$, where $p_{\text{max}} = \max\{p_1,p_2,\cdots,p_K\}$. This expression indicates that $p_{\text{max}}$ is the test statistic and $\varepsilon$ is the critical value.  We note that when the individual p-values are based on $z$-statistics, $p_{\text{max}}$ corresponds to the likelihood ratio test statistic \citep{liu2022large}. 

\begin{remark}
In some existing works~\citep[e.g.,][]{liu2022large,sun2024testing}, the composite null testing setup focuses on settings where the individual p-values $p_k$ are derived from $z$-statistics. In contrast, we do not impose this restriction: $p_k$ may arise from test statistics with any continuous null distribution (e.g., chi-square distributions  or mixtures of chi-square distributions), which makes our setup more general.
\end{remark}

\subsection{The formulation of a large number of composite null testing}

In contemporary large-scale mediation, replication, and pleiotropy analyses, one could examine hundreds of thousands or even millions of mediators or variables (e.g., SNPs) simultaneously. Statistically, this amounts to testing a vast number of composite null hypotheses.
Let $\mathbf{p}_i = (p_{i1},p_{i2},\cdots,p_{iK})^T$ denote the p-value vector associated with the $i$-th composite null hypothesis, for $i=1,2,\cdots,N$. For example, in a replication analysis, $\mathbf{p}_i$ represents the p-values from $K$ studies for the $i$-th SNP, and $N$ is the total number of SNPs included in the analysis. When $N$ is large (e.g., $N = 10^5$), it is common to take an empirical Bayes perspective~\citep{heller2014replicability,dai2022multiple,liu2025simple} by viewing the $\mathbf{p}_i$'s as identically distributed (but not necessarily independent). The distribution of $\mathbf{p}_i$'s is a mixture of $2^K$ distributions, i.e.,
\begin{equation}\label{eq:D}
  \mathcal {D} = \sum_{b=0}^{2^{K}-1} \pi_b \mathcal {F}_{1,b} \times \mathcal {F}_{2,b} \times \cdots \times \mathcal {F}_{K,b},
\end{equation}
where $\pi_b$ represents the proportion of p-value vectors arising from configuration $H_b$, satisfying $\sum_b \pi_b = 1$. In other words, the p-value vectors $\mathbf{p}_i$'s can be regarded as $N$ (not necessarily independent) observations drawn from the mixture distribution $\mathcal{D}$.

We denote the class of all the possible distributions of $\mathbf{p}_i$ as
\[
\mathbb{D} = \left \{\mathcal {D}: \sum_b \pi_b = 1, \pi_b \geq 0, 
\mathcal {F}_{k,b} \prec \mathcal {U} \; \text{whenever} \; 
\mathcal {F}_{k,b} 
\neq 
\mathcal {U} 
\right \}
,
\]
{which forms a nonparametric family under a minimal assumption on $\mathcal{F}_{k,b}$, namely, $\mathcal{F}_{k,b}\prec\mathcal{U}$.
Imposing additional restrictions on $\mathcal{F}_{k,b}$ narrows the class $\mathbb{D}$. While such restrictions may be appropriate in specific applications, the present work considers the full class $\mathbb{D}$ defined above.}

Let $\pi_0^*$ and $\pi_a^*$ denote the proportion of p-value vectors that belong to the composite null $\mathbb{H}_0$ and alternative $\mathbb{H}_a$, respectively. In other words, $\pi_a^* = \pi_b$ with $b = 2^K-1$, and $\pi_0^* = 1- \pi_a^*$. We can rewrite the distribution $\mathcal {D}$ as
\[
 \mathcal {D} = \pi_0^* \mathcal {D}_0 + \pi_a^* \mathcal {D}_a,
\]
where $\mathcal {D}_0$ and $\mathcal {D}_a$ denote the distribution of $\mathbf{p}_i$ under $\mathbb{H}_0$ and $\mathbb{H}_a$, respectively. 

We say that $\mathcal {D}$ corresponds to \textit{the complete null scenario} if $\pi_a^* = 0$, which implies that
all p-value vectors are from the null $\mathbb{H}_0$.
Denote the class of distributions corresponding to this scenario as
\begin{equation}\label{eq:null:class}
  \mathbb{D}_{0} = \{\mathcal {D} \in \mathbb{D}: \pi_a^* = 0 \},
\end{equation}
which is clearly a subset of $\mathbb{D}$. It is also evident that $\mathcal {D}_0 \in \mathbb{D}_{0}$.

Under this empirical Bayes formulation, the type I error associated with the rejection region $R_{K,\varepsilon}$ for testing the composite null $\mathbb{H}_0$ is given by
\begin{equation*}
  \alpha_\varepsilon = \text{Pr}_{\mathcal {D}_0} (R_{K,\varepsilon}),
\end{equation*}
where the subscript $\mathcal {D}_0$ emphasizes that the probability is taken under the distribution $\mathcal {D}_0$. In other words, $\alpha_\varepsilon$ is the type I error of a fixed rejection region indexed by the cutoff $\varepsilon$. In practice, $\alpha_\varepsilon$ is unknown because the null distribution $\mathcal{D}_0$ is unknown. If $\alpha_\varepsilon$ were available, as in classical testing, one could proceed in the usual way by selecting the cutoff $\varepsilon$. Specifically, the cutoff could be calibrated using $\alpha_\varepsilon$ to achieve a pre-specified multiple testing error rate, such as an FDR of 0.05. Therefore, the primary challenge in composite null testing stems from the fact that $\alpha_\varepsilon$ is unknown.

Since $\alpha_\varepsilon$ is determined by $\mathcal {D}_0$, a straightforward idea is to adopt the empirical null approach~\citep{efron2004large}, i.e., estimating the null distribution $\mathcal {D}_0$ using the observed p-value vectors. Indeed, many existing methods are based on the empirical null approach, including~\cite{liu2022large,dai2022multiple,sun2024testing}.
In the distribution $\mathcal {D}_0$, the distributions $\mathcal {F}_{k,b}$'s corresponding to individual null hypotheses (i.e., when $H_{k,0}^{\text{ind}}$ holds) are known to follow the uniform distribution $\mathcal {U}$. However, the remaining distributions $\mathcal {F}_{k,b}$'s, together with the mixture proportions $\pi_b$'s, are unknown and must be estimated. This is challenging for several reasons. First, without parametric assumptions on $\mathcal {F}_{k,b}$, each $\mathcal {F}_{k,b}$ needs to be estimated nonparametrically, which is inherently difficult. Second, accurate estimation of mixture proportions could be also  challenging in some situations~\citep{yang2024causal}. Third, even for moderate values of $K$ (e.g., $K=4$), the number of parameters involved in $\mathcal {D}$ can already be quite large, which further increases the difficulty of reliable estimation. In addition, as discussed later in Section~\ref{subsec:power:issue}, the class $\mathbb {D}$ may also suffer from identifiability issues, making the estimation problem even more complicated.


Note that estimating the null distribution $\mathcal{D}_0$ is only an intermediate step, whereas our ultimate goal is to estimate the type I error $\alpha_\varepsilon$. 
We circumvent the intermediate step of the unknown parameters in $\mathcal{D}_0$ by estimating $\alpha_\varepsilon$ directly. This idea is feasible here because we observe that the symmetry of the rejection region $R_{K,\varepsilon}$ can be fully exploited in constructing estimators of $\alpha_\varepsilon$. In fact, the estimation of $\alpha_\varepsilon$ is substantially easier than that of the unknown parameters in $\mathcal{D}_0$. In the next section, we will introduce our proposed estimator of $\alpha_\varepsilon$.

\begin{remark}\label{rem:interpretation}
The mixture formulation~\eqref{eq:D} admits both empirical Bayes and frequentist interpretations. Under the empirical Bayes interpretation, the configurations of the composite hypotheses are viewed as random, and the p-value vectors follow the mixture distribution $\mathcal D$. Under the frequentist interpretation, the configurations are fixed, and $\pi_b$ represents the limiting proportion of hypotheses belonging to configuration $H_b$. As $N\to\infty$, the distribution obtained by averaging over all hypotheses converges to $\mathcal D$, leading to the same asymptotic mixture representation. A formal description of the fixed-configuration asymptotic framework and its connection to the limiting mixture distribution $\mathcal D$ is provided in the Supplementary Materials.
\end{remark}

\section{The proposed method}\label{Sec:method}

\subsection{Desirable properties of a type I error estimator}\label{Subsec:property}

Let $\hat{\alpha}_\varepsilon$ denote an estimator of the type I error $\alpha_\varepsilon$, which is a function of the observed data (i.e., the p-value vectors). Since the type I error is a probability, we restrict attention to bounded estimators throughout the paper.  Ideally, we would like $\hat{\alpha}_\varepsilon$ to satisfy $E_{\mathcal {D}} (\hat{\alpha}_\varepsilon) = \alpha_\varepsilon$, which indicates that the type I error is exactly controlled at the nominal level $\alpha_\varepsilon$. If $E_{\mathcal {D}} (\hat{\alpha}_\varepsilon) > \alpha_\varepsilon$, the type I error is overestimated, resulting in a conservative (or deflated) test that still maintains type I error control. Conversely, $E_{\mathcal {D}} (\hat{\alpha}_\varepsilon) < \alpha_\varepsilon$ indicates type I error inflation or anti-conservativeness. 

The classical joint significance test (JT)~\citep{mackinnon2002comparison} can be viewed as using the estimator $\hat{\alpha}_{\varepsilon,JT} = \varepsilon$ to estimate $\alpha_\varepsilon$. Here, $\hat{\alpha}_{\varepsilon,JT}$ is a degenerate random variable taking the constant value $\varepsilon$ with probability one. Since all the $\mathcal {F}_{k,b}$'s are stochastically no larger than the uniform distribution $\mathcal {U}$, it follows that the type I error $\alpha_\varepsilon$ is always bounded by $\varepsilon$, i.e., $\alpha_\varepsilon \leq \varepsilon$. Hence, we have $E_{\mathcal {D}} (\hat{\alpha}_{\varepsilon,JT}) \geq \alpha_\varepsilon$ for any $\mathcal {D} \in \mathbb{D}$, which indicates that the joint significance test always controls the type I error. However, for most distributions in $\mathbb{D}$, the estimated type I error (i.e., $\varepsilon$) is much larger than $\alpha_\varepsilon$, rendering the joint significance test overly conservative and underpowered. Hence, when designing an estimator $\hat{\alpha}_\varepsilon$, our goal is not only to maintain valid type I error control (i.e., $E_{\mathcal {D}} (\hat{\alpha}_\varepsilon) > \alpha_\varepsilon$), but also to make the resulting test powerful.

Ideally, one would seek an estimator satisfying $E_{\mathcal {D}} (\hat{\alpha}_\varepsilon) = \alpha_\varepsilon$ for any $\mathcal {D} \in \mathbb{D}$. However, this requirement is unattainable because the class $\mathbb{D}$ is too broad (see {Theorem~\ref{Thm:worst}} for details). It is therefore necessary to restrict the unbiasedness requirement to a suitable subclass of $\mathbb{D}$. A natural choice is $\mathbb{D}_0$, defined in~\eqref{eq:null:class}, which corresponds to the complete null scenario.

\begin{definition}
 We call an estimator $\hat{\alpha}_\varepsilon$ unbiased under the complete null scenario if $E_{\mathcal{D}}(\hat{\alpha}_\varepsilon) = \alpha_\varepsilon$ for all $\mathcal {D} \in \mathbb{D}_0$.
\end{definition}

We consider the following properties desirable for an estimator $\hat{\alpha}_\varepsilon$:
\begin{enumerate}
  \item[(A)] $\hat{\alpha}_\varepsilon$ is unbiased under the complete null scenario;
  \item[(B)] $E_{\mathcal {D}}(\hat{\alpha}_\varepsilon)\geq \alpha_\varepsilon$ for any $\mathcal {D} \in \mathbb{D}$.
\end{enumerate}

Although the specific contexts differ, these properties are conceptually aligned with those of the {Benjamini--Hochberg (BH) procedure}, which is known to control the FDR at the level $\pi_0^*\alpha_{FDR}$, where $\pi_0^*$ denotes the proportion of true null hypotheses. In particular, the BH procedure achieves exact FDR control when $\pi_0^* = 1$ (i.e., the complete null scenario) and becomes conservative when $\pi_0^* < 1$~\citep{benjamini1995controlling}. Analogously, the two properties above aim to ensure that $\hat{\alpha}_\varepsilon$ is both valid and powerful, striking a balance between error control and efficiency.


\subsection{The proposed estimator of \texorpdfstring{$\alpha_\varepsilon$}{alpha epsilon}}

Our proposed estimator of $\alpha_\varepsilon$ has a simple form. Recall that we observe a total of $N$ p-value vectors, each corresponding to one composite hypothesis (e.g., a mediator or SNP). For $j= 0,1,\cdots, K$, let $N_{j,\varepsilon}$ be the number of p-value vectors falling into the region $R_{j,\varepsilon}$ as defined in~\eqref{eq:region}. These regions partition the $K$-dimensional unit cube $[0,1]^K$ according to how many components of a p-value vector fall below the threshold $\varepsilon$. Note that the counts $N_{j,\varepsilon}$'s are random variables. Our proposed estimator depends on the data only through these counts and is given by
\[
  \widehat{\alpha}_{\varepsilon,MO} = \frac{1}{N}\sum_{j=0}^{K-1}  - \left(\frac{-\varepsilon}{1-\varepsilon}\right)^{K-j} N_{j,\varepsilon}.
\]
{As will be shown later, we establish two minimax optimality properties associated with this estimator, motivating the subscript ``$MO$" in its notation.}   Moreover, because it only relies on the simple counts ${N_{j,\varepsilon}}$'s and takes the form of a weighted linear combination of these counts, its computation is extremely efficient, an additional practical advantage of our method.

A natural question at this point is how the estimator $\widehat{\alpha}_{\varepsilon,MO}$ is derived. Unlike classical estimators derived from general principles such as maximum likelihood or the method of moments, there is no standard rule for constructing estimators that satisfy the properties outlined in Section~\ref{Subsec:property}. Our derivation of $\widehat{\alpha}_{\varepsilon,MO}$ is based on mathematical insights gained from analyzing the expectation of candidate estimators. One key insight is the symmetry of the rejection region $R_{K,\varepsilon}$ with respect to the $K$ dimensions, which plays a central role in the construction of $\hat{\alpha}_{\varepsilon,MO}$. 

We begin by establishing a system of functional equations that characterize the expectation of the estimator, based on properties (A) and (B). Solving this system is in general analytically challenging.  By exploiting the symmetry of $R_{K,\varepsilon}$, we are able to substantially simplify the problem and obtain a tractable solution, leading to the explicit form of $\hat{\alpha}_{\varepsilon,MO}$. Interestingly, this form turns out to be closely related to a special function with favorable analytic properties (see Lemma 2 in the Supplementary Materials). These properties also serve as useful mathematical tools that significantly shorten the proofs of the main theoretical results in Section~\ref{Secsub:expectation}.

\subsection{The proposed procedure for FDR control}

 {For large-scale composite null testing, we use the proposed $\hat{\alpha}_{\varepsilon,MO}$ to construct an estimator of the FDR associated with each fixed rejection region. Specifically, for any $\varepsilon >0$, we define}
\begin{equation}\label{eq:FDR}
 {\widehat{\text{FDR}}}_N(\varepsilon) = \frac{N\hat{\alpha}_{\varepsilon,MO}}{N_{K,\varepsilon} \vee 1},
\end{equation}
where $\vee$ means taking the maximum of the two quantities. 
{Given a pre-specified level $\alpha_{FDR}$, we search over $0<\varepsilon\leq0.5$ and select the largest cutoff whose estimated FDR does not exceed $\alpha_{FDR}$, i.e.,
\begin{equation}\label{eq:crival}
\hat{\varepsilon}_N
=
\sup\left(
\left\{0<\varepsilon\leq0.5:
{\widehat{\text{FDR}}}_N(\varepsilon)\leq\alpha_{FDR}
\right\}\cup\{0\}
\right).
\end{equation}
The inclusion of $\{0\}$ specifies that no hypothesis is rejected if there is no positive cutoff satisfying the estimated FDR constraint. We restrict the cutoff search to $0<\varepsilon\leq0.5$. This constraint is primarily technical, as the cutoffs of practical interest are typically small. It ensures that the weights on the empirical counts in $\widehat{\alpha}_{\varepsilon,MO}$ have absolute values at most one, avoiding the instability that can arise as these weights grow unbounded in magnitude when $\varepsilon$ approaches one. The data-driven cutoff $\hat{\varepsilon}_N$ defines our method for FDR control: we reject the $i$th composite null hypothesis if $p_{i,\max}\leq\hat{\varepsilon}_N$, where $p_{i,\max}=\max\{p_{i1},p_{i2},\ldots,p_{iK}\}$.
We refer to the proposed test as the Minimax Optimal Test for Composite Nulls (MOTCON). From the perspective of implementation, the proposed method can be related to applying the BH procedure to estimated composite p-values, with details provided in Section~2.1 of the Supplementary Materials.
}

\section{Theoretical properties}\label{Sec:theory}

\subsection{The expectation of the proposed estimator}\label{Secsub:expectation}

As mentioned in Section~\ref{Subsec:property}, we would like to find an estimator that satisfies the desired properties (A) and (B).
Our first theorem shows that our proposed estimator satisfies the desired property (A), i.e., $\hat{\alpha}_{\varepsilon,MO}$ is unbiased under the complete null scenario.
\begin{theorem}\label{Thm:1}
  For any $\mathcal {D} \in \mathbb{D}_0$, we have $E_{\mathcal{D}}(\hat{\alpha}_{\varepsilon,MO}) = \alpha_\varepsilon$.
\end{theorem}

The proof is given in the supplementary materials. Recall that the desired property (B) requires $E_{\mathcal {D}}(\hat{\alpha}_\varepsilon)\geq \alpha_\varepsilon$ for any $\mathcal {D} \in \mathbb{D}$. The following theorem indicates that properties (A) and (B) actually cannot be satisfied simultaneously, i.e., no estimator that is unbiased under the complete null scenario can satisfy property (B)
over the entire class $\mathbb{D}$. For any fixed $0<\rho<1$, define
\[
  \mathbb D_{\rho}= \{\mathcal D\in\mathbb D:\pi_a^*(\mathcal D)=\rho\},
\]
which collects distributions in $\mathbb D$ whose non-null proportion is fixed at $\rho$.

\begin{theorem}\label{Thm:worst}
  For any estimator $\hat{\alpha}_\varepsilon$ that is unbiased under the complete null scenario and any $ 0 <\rho <1$, we have
  \begin{equation*}
    \sup_{\mathcal {D}\in \mathbb{D}_{\rho}} \frac{\alpha_\varepsilon - E_{\mathcal{D}}(\hat{\alpha}_\varepsilon)}{\alpha_\varepsilon} \geq \rho(1-\varepsilon^{K-1}).
  \end{equation*}
\end{theorem}

Theorem~\ref{Thm:worst} characterizes the worst-case behavior of any estimator that is unbiased under the complete null scenario. Specifically, for such an estimator, there exists a distribution $\mathcal{D} \in \mathbb{D}$ such that $E_{\mathcal{D}}(\hat{\alpha}_\varepsilon) < \alpha_\varepsilon$.
{Although property (B) cannot be achieved, we will later show that the estimator $\hat{\alpha}_{\varepsilon,MO}$, when used for FDR control, enjoys a property that is even more favorable in a certain sense.}

We also note that Theorem~\ref{Thm:worst} focuses on the \textit{relative downward bias} of the estimator, which is particularly important in practice because $\alpha_\varepsilon$ is often small. For instance, when $\alpha_\varepsilon = 0.001$, an estimator with an expected value of 0.0001 may have a small absolute bias but still incurs a large relative bias. In such cases, relative bias offers a more meaningful measure of estimation accuracy.

The following theorem is a key result about the proposed estimator $\hat{\alpha}_{\varepsilon,MO}$ and its proof is provided in the supplementary materials.

\begin{theorem}\label{Thm:key}
  For any $0<\varepsilon<1$ and any $ 0 <\rho <1$, we have
\[
  \sup_{\mathcal {D}\in \mathbb{D}_{\rho}} \frac{\alpha_\varepsilon - E_{\mathcal{D}}(\hat{\alpha}_{\varepsilon,MO})}{\alpha_\varepsilon} \leq \rho.
\]
For a given $\mathcal D\in\mathbb D_\rho$, equality holds if and only if $\text{Pr}_{\mathcal {D}_a} (R_{K,\varepsilon}) = 1$, i.e., the power is 1.
\end{theorem}
Theorem~\ref{Thm:key} establishes an upper bound for the maximum relative downward bias of our estimator $\hat{\alpha}_{\varepsilon,MO}$. Note that Theorem~\ref{Thm:worst} provides a lower bound for the maximum relative downward bias of any estimator that is unbiased under the complete null scenario. Since the cutoff $\varepsilon$ is typically small in practice (e.g., $\varepsilon < 0.01$), the lower and upper bounds are close. Together, Theorems~\ref{Thm:worst} and~\ref{Thm:key} imply that $\hat{\alpha}_{\varepsilon,MO}$ is nearly minimax optimal with respect to type I error control, meaning its maximum relative downward bias is nearly the smallest possible. {We note that this near-minimax property concerns underestimation of the type I error and does not, by itself, limit conservativeness or guarantee high power. Further discussion of the role of this criterion is provided in Section~1.7 of the Supplementary Materials. In Section~\ref{subsec:power:issue}, we establish a second minimax property that more directly addresses conservativeness in FDR estimation.}

Equivalently, Theorem~\ref{Thm:key} states that, for any
$\mathcal D\in\mathbb D$, the relative downward bias of
$\hat{\alpha}_{\varepsilon,MO}$ is bounded above by its non-null proportion
$\pi_a^*$.
{This means that $\hat{\alpha}_{\varepsilon,MO}$ may be relatively anti-conservative in estimating the type I error $\alpha_\varepsilon$, but the degree of relative anti-conservativeness is at most $\pi_a^*$. However, as discussed earlier, $\hat{\alpha}_{\varepsilon,MO}$ is ultimately used for FDR control. For a fixed rejection region $R_{K,\varepsilon}$, FDR estimation requires comparing the false-rejection probability $\pi_0^*\alpha_\varepsilon$ with the overall rejection probability. A direct plug-in approach would generally estimate $\pi_0^*$ and $\alpha_\varepsilon$ separately. However, since $\pi_0^*=1-\pi_a^*$, Theorem~\ref{Thm:key} implies that $E_{\mathcal D}\{\hat{\alpha}_{\varepsilon,MO}\}\geq(1-\pi_a^*)\alpha_\varepsilon=\pi_0^*\alpha_\varepsilon$. Thus, $\hat{\alpha}_{\varepsilon,MO}$ can be used directly to estimate $\pi_0^*\alpha_\varepsilon$. This explains why our FDR estimator in~\eqref{eq:FDR} does not require a separate estimate of $\pi_0^*$.

Notably, substantial effort has been devoted to estimating $\pi_0^*$ to improve the power of FDR-controlling procedures, such as the BH procedure~\citep[see, e.g.,][]{jin2007estimating}. However, with $\hat{\alpha}_{\varepsilon,MO}$, a separate estimate of $\pi_0^*$ becomes unnecessary. In this regard, the property established in Theorem~\ref{Thm:key} can be viewed as more favorable than property (B), as it allows $\hat{\alpha}_{\varepsilon,MO}$ to estimate $\pi_0^*\alpha_\varepsilon$ directly without requiring explicit estimation of $\pi_0^*$.}

\subsection{Asymptotic control of FDR}\label{subsec:asym:fdr}

{We study the asymptotic FDR control of the data-driven procedure defined by the cutoff $\hat{\varepsilon}_N$ in~\eqref{eq:crival} as $N\rightarrow +\infty$.}  Following the frequentist interpretation described in Remark~\ref{rem:interpretation}, the configurations of the composite hypotheses are treated as fixed. Throughout this subsection, we drop the dependency on $\mathcal {D}$ to simplify the notation, since the results hold for any $\mathcal {D} \in \mathbb{D}$ unless stated otherwise.
 The observed data can be viewed as an $N\times K$ p-value matrix. We assume that p-values from different columns (e.g., studies) are independent; that is, $\{p_{ik}, i = 1,2,\cdots,N\}$ and $\{p_{il}, i = 1,2,\cdots,N\}$ are independent whenever $k\neq \ell$. Dependence across rows (e.g., SNPs) is allowed within each column, so the p-values $\{p_{ik}: i=1,\ldots,N\}$ may be dependent for each fixed $1\leq k\leq K$. We impose the following condition on the dependency structure, which characterizes a form of weak dependence.
\begin{condition}\label{Con:depen}
  For any $1 \leq k \leq K$ and any $ 0< \varepsilon < 1$,
\[
  \frac{1}{N^2}\sum_{1 \leq i\neq i' \leq N} \left|\text{Pr} (p_{ik} \leq \varepsilon, p_{i'k} \leq \varepsilon) - \text{Pr} (p_{ik} \leq \varepsilon)\text{Pr} (p_{i'k} \leq \varepsilon)\right| \rightarrow 0,
\]
as $N\rightarrow +\infty$.
\end{condition}
This condition is satisfied under many commonly encountered dependence structures. For instance, it holds if each $p_{ik}$ is dependent on only a finite number of other individual p-values. It also applies to AR(1)-type dependence. In many applications, condition~\ref{Con:depen} is also reasonable. For example, in genetic association studies, SNPs typically exhibit local correlation--being dependent only on nearby SNPs in the genome--thus satisfying the condition.


 We first consider a fixed rejection region $R_{K,\varepsilon}$. Note that $N_{K,\varepsilon}$ is the total number of rejections. Let $N_{K,\varepsilon}^{0}$ be the number of rejected hypotheses that belong to the composite null $\mathbb{H}_0$. The false discovery proportion (FDP) and FDR for a fixed $\varepsilon$ are, respectively,
\[
  \text{FDP}_N(\varepsilon)
  =\frac{N_{K,\varepsilon}^{0}}{N_{K,\varepsilon}\vee 1},
  \qquad
  \text{FDR}_N(\varepsilon)=E\{\text{FDP}_N(\varepsilon)\}.
\]
The following lemma gives the uniform limits of the fixed-cutoff FDR and our proposed estimator ${\widehat{\text{FDR}}}_N(\varepsilon)$ defined in~\eqref{eq:FDR}.

\begin{lemma}\label{lemma:asym:fdr}

  Under Condition~\ref{Con:depen}, for any fixed constants $0<c_{\rm low}<c_{\rm up}<1$, as $N\rightarrow +\infty$, we have
  \[
  \sup_{\varepsilon\in[c_{\rm low},c_{\rm up}]}
  \left|
  \text{FDR}_N(\varepsilon)-\text{FDR}_\infty(\varepsilon)
  \right|
  \longrightarrow0,
  \]
  where $\text{FDR}_\infty(\varepsilon)\stackrel{\text{def}}{=}\pi_0^*\alpha_\varepsilon/\text{Pr}(R_{K,\varepsilon})$, and
  \[
  \sup_{\varepsilon\in[c_{\rm low},c_{\rm up}]}
  \left|
  {\widehat{\text{FDR}}}_N(\varepsilon)-h(\varepsilon)
  \right|
  \stackrel{p}{\longrightarrow}0,
  \]
  where $h(\varepsilon)\stackrel{\text{def}}{=}E(\hat{\alpha}_{\varepsilon,MO})/\text{Pr}(R_{K,\varepsilon})$.

\end{lemma}

 It follows from Theorem~\ref{Thm:key} that $h(\varepsilon) \geq \text{FDR}_\infty(\varepsilon)$. Hence, Lemma~\ref{lemma:asym:fdr} indicates that the estimated FDR asymptotically bounds the actual FDR associated with the fixed rejection region $R_{K,\varepsilon}$.


 In practice, the cutoff is data-driven rather than fixed. The FDR of the proposed procedure is therefore
\[
  \text{FDR}^{\rm data}_N(\hat{\varepsilon}_N)
  =E\{\text{FDP}_N(\hat{\varepsilon}_N)\}.
\]
To establish its asymptotic control, we impose the following regularity condition on $h(\varepsilon)$ over the same bounded interval used to select $\hat{\varepsilon}_N$.
\begin{condition}\label{Con:h}
  Let
  $\varepsilon^*=\sup
  \left\{0<\varepsilon\leq0.5:h(\varepsilon)\leq\alpha_{FDR}\right\}.$
  For some constant $c_0>0$ satisfying $0<\varepsilon^*-c_0<\varepsilon^*+c_0<0.5$, the function $h(\varepsilon)$ is continuous and strictly increasing on $[\varepsilon^*-c_0,\varepsilon^*+c_0]$. In addition, $\inf_{\varepsilon^*+c_0\leq\varepsilon\leq0.5}
  h(\varepsilon)>\alpha_{FDR}.$
\end{condition}
{Condition~\ref{Con:h} is a technical regularity condition of a type commonly used in asymptotic analyses of FDR procedures~\citep{genovese2002operating,storey2004strong}. It ensures that $h(\varepsilon)$ crosses the target FDR level at a positive interior cutoff and that the resulting cutoff is stable under estimation.}
The following theorem establishes asymptotic FDR control for the complete data-driven procedure. Its proof is given in the supplementary materials.
\begin{theorem}\label{Thm:fdr:control}
  Suppose that Conditions~\ref{Con:depen} and~\ref{Con:h} hold. Then $\hat{\varepsilon}_N\stackrel{p}{\longrightarrow}\varepsilon^*$ and
  $
  \text{FDR}^{\rm data}_N(\hat{\varepsilon}_N)
  \longrightarrow
  \text{FDR}_\infty(\varepsilon^*)
  \leq\alpha_{FDR}.
  $
\end{theorem}
The nominal FDR level may be attained when the equality condition in Theorem~\ref{Thm:key} holds at the limiting cutoff $\varepsilon^*$. This achievability underscores the efficiency of our method $\hat{\varepsilon}_N$: it not only guarantees asymptotic FDR control, but also has the potential to approach the target FDR level, {thereby helping to limit the loss of statistical power due to conservativeness.}

{
\begin{remark}
Condition~\ref{Con:h} imposes a local continuity requirement on the limiting estimated FDR curve. In finite samples, the estimated FDR curve is piecewise continuous with jumps. Fluctuations in this curve may lead to an unstable cutoff in some extreme or degenerate settings, such as when the composite null reduces to the global null, under which all individual null hypotheses are true. We therefore introduce a stability check, with details provided in Section~2.2 of the Supplementary Materials.
\end{remark}

\begin{remark}\label{rem:fdr:complete:null}
Theorem~\ref{Thm:fdr:control} does not cover the case $\pi_0^*=1$, which violates Condition~\ref{Con:h}. A similar limitation is also noted for the asymptotic FDR guarantee of AdaFilter BH by \citet[Remark~4.3]{wang2022detecting}. In the simulations in Section~\ref{Sec:simu}, we consider settings where $\pi_0^*$ is close to one, including $\pi_0^*=0.99$.
\end{remark}

\subsection{Non-identifiability and least conservative FDR estimation}\label{subsec:power:issue}

The preceding results establish that our proposed procedure asymptotically controls the FDR at the nominal level. Beyond ensuring FDR control, we would also like the actual FDR to be close to the nominal level, thereby reducing conservativeness and improving statistical power. In our setting, however, some conservativeness is unavoidable in certain cases due to the non-identifiability inherent in the composite null testing problem, as we explain below.

Let $\btheta$ denote the unknown parameters in $\mathcal D$, including the proportions $\pi_b$ and the distributions $\mathcal F_{k,b}$ under the individual alternatives (i.e., $H_{k,a}^{\mathrm{ind}}$). For each parameterization $\btheta$, the limiting FDR for the rejection region $R_{K,\varepsilon}$, defined in Section~\ref{subsec:asym:fdr}, can be written as
\[
\mathrm{FDR}_{\infty}(\varepsilon;\btheta)
=
\frac{\pi_0^*(\btheta)\,\alpha_\varepsilon(\btheta)}
{{\Pr\nolimits_{\mathcal D(\btheta)}(R_{K,\varepsilon})}},
\]
where we have made the dependence on $\btheta$ explicit in the notation. For simplicity, we refer to this quantity as the FDR under parameterization $\btheta$, with the rejection region $R_{K,\varepsilon}$ understood to be fixed. {When $\pi_0^*(\btheta)=0$, we define this FDR to be zero.}

Although each parameterization $\btheta$ determines an FDR, this FDR need not be uniquely determined by the mixture distribution $\mathcal D(\btheta)$. In practice, we only observe p-value vectors drawn from this mixture distribution, without knowing which configuration $H_b$ each vector belongs to. Different parameterizations may yield the same mixture distribution but different FDRs. Specifically, it is possible to have $\btheta_1\ne\btheta_2$ such that
\[
\mathcal D(\btheta_1)=\mathcal D(\btheta_2),
\qquad
\mathrm{FDR}_{\infty}(\varepsilon;\btheta_1)
\ne
\mathrm{FDR}_{\infty}(\varepsilon;\btheta_2).
\]
Thus, even knowing the mixture distribution exactly would not uniquely determine the FDR. In this sense, the FDR is not identifiable. {This issue has the same underlying source as in the two-component mixture framework used by \citet{john2002a}. Without additional identifying assumptions, different null proportions and component distributions may yield the same mixture distribution, as discussed by \citet{genovese2004stochastic}.}

Table~\ref{tab:fdr:nonidentifiability} provides a simple example in which two parameterizations yield the same mixture distribution, but the FDR under $\btheta_2$ is substantially larger than that under $\btheta_1$. Since we only observe p-value vectors drawn from this mixture distribution, we cannot distinguish between the two parameterizations based on the data. To avoid underestimating the FDR in either case, we must accommodate the larger FDR under $\btheta_2$, which necessarily leads to conservativeness under $\btheta_1$. This illustrates why some conservativeness is unavoidable in our problem.

\begin{table}[!htbp]
\centering
\caption{A Non-identifiability example of the FDR when $K=2$. Let $\mathcal U=\mathrm{Unif}(0,1)$, $\mathcal A=\mathrm{Unif}(0,0.01)$, and $\mathcal B=\frac49\mathcal U+\frac59\mathcal A$. Each hypothesis row reports its mixture proportion and conditional joint distribution.}
\label{tab:fdr:nonidentifiability}
\begin{tabular}{lcc}
\toprule
Hypothesis & Parameterization $\btheta_1$ & Parameterization $\btheta_2$ \\
\midrule
$H_0=(0,0)$ & $0.01,\quad\mathcal U\times\mathcal U$ & $0.25,\quad\mathcal U\times\mathcal U$ \\
$H_1=(0,1)$ & $0.09,\quad\mathcal U\times\mathcal B$ & $0.25,\quad\mathcal U\times\mathcal A$ \\
$H_2=(1,0)$ & $0.09,\quad\mathcal B\times\mathcal U$ & $0.25,\quad\mathcal A\times\mathcal U$ \\
$H_3=(1,1)$ & $0.81,\quad\mathcal B\times\mathcal B$ & $0.25,\quad\mathcal A\times\mathcal A$ \\
\midrule
$\mathrm{FDR}_\infty(0.01;\btheta)$ & $0.40\%$ & $1.97\%$ \\
\midrule
\multicolumn{3}{c}{$\mathcal D(\btheta_1)=\mathcal D(\btheta_2)=(\frac12\mathcal U+\frac12\mathcal A)\times(\frac12\mathcal U+\frac12\mathcal A)$} \\
\bottomrule
\end{tabular}
\end{table}

Although some conservativeness is unavoidable, reducing it as much as possible is important for achieving high statistical power. For a fixed cutoff $\varepsilon$, consider an FDR estimator $\widetilde{\mathrm{FDR}}_N(\varepsilon)$ with a deterministic probability limit, $\widetilde{\mathrm{FDR}}_N(\varepsilon)\stackrel{p}{\longrightarrow}\widetilde h(\varepsilon;\btheta)$. We call this estimator \textit{valid} if
\[
\widetilde h(\varepsilon;\btheta)
\geq
\mathrm{FDR}_\infty(\varepsilon;\btheta)
\qquad\text{for every }\btheta.
\]
This validity requirement ensures that the estimator does not asymptotically underestimate the FDR under any parameterization. Among valid estimators, a smaller probability limit gives a less conservative estimate of the FDR.

For a fixed cutoff $\varepsilon$, define $r_{j,\varepsilon}(\btheta)=\Pr\nolimits_{\mathcal D(\btheta)}(R_{j,\varepsilon})$, $j=0,\ldots,K$, and write $\mathbf r_\varepsilon(\btheta)=(r_{0,\varepsilon}(\btheta),\ldots,r_{K,\varepsilon}(\btheta))^T$. For a given probability vector $\mathbf r_\varepsilon$, define
\[
\Theta_\varepsilon(\mathbf r_\varepsilon)
=
\left\{
\btheta:
\mathcal D(\btheta)\in\mathbb D,\ 
\mathbf r_\varepsilon(\btheta)=\mathbf r_\varepsilon
\right\}.
\]
The set $\Theta_\varepsilon(\mathbf r_\varepsilon)$ contains all parameterizations yielding the same region probability vector $\mathbf r_\varepsilon$, but their corresponding FDRs may differ. Since these FDRs lie in $[0,1]$, they have a supremum whenever this set is nonempty. The following theorem shows that this supremum equals the probability limit of our proposed FDR estimator in~\eqref{eq:FDR}. {Its proof is provided in the Supplementary Materials.}

\begin{theorem}\label{Thm:sharp:bound}
Fix $K\geq2$ and $0<\varepsilon<1$. For every probability vector $\mathbf r_\varepsilon$ such that $\Theta_\varepsilon(\mathbf r_\varepsilon)\neq\varnothing$,
\begin{equation}\label{eq:sharp:supremum}
\sup_{\btheta\in\Theta_\varepsilon(\mathbf r_\varepsilon)}
\mathrm{FDR}_\infty(\varepsilon;\btheta)
=
h(\varepsilon;\mathbf r_\varepsilon),
\end{equation}
where $h(\varepsilon;\mathbf r_\varepsilon)=-\frac{1}{r_{K,\varepsilon}}\sum_{j=0}^{K-1}\left(\frac{-\varepsilon}{1-\varepsilon}\right)^{K-j}r_{j,\varepsilon}$ is the probability limit of the proposed FDR estimator in~\eqref{eq:FDR} under the conditions of Lemma~\ref{lemma:asym:fdr}. This is the same function $h(\varepsilon)$ defined in Lemma~\ref{lemma:asym:fdr}, rewritten in terms of the region probabilities $\mathbf r_\varepsilon$. The supremum is attained by a parameterization in $\Theta_\varepsilon(\mathbf r_\varepsilon)$.
\end{theorem}

{
Theorem~\ref{Thm:sharp:bound} shows that our proposed FDR estimator converges to the largest FDR among parameterizations in $\Theta_\varepsilon(\mathbf r_\varepsilon)$. Consider any valid FDR estimator $\widetilde{\mathrm{FDR}}_N(\varepsilon)$ whose probability limit depends on $\btheta$ only through $\mathbf r_\varepsilon(\btheta)$, so that $\widetilde{\mathrm{FDR}}_N(\varepsilon)\stackrel{p}{\longrightarrow}\widetilde h(\varepsilon;\mathbf r_\varepsilon(\btheta))$. Validity requires
\[
\widetilde h(\varepsilon;\mathbf r_\varepsilon)
\geq
\sup_{\btheta\in\Theta_\varepsilon(\mathbf r_\varepsilon)}
\mathrm{FDR}_\infty(\varepsilon;\btheta)
=h(\varepsilon;\mathbf r_\varepsilon).
\]
Thus, our proposed estimator attains the smallest valid probability limit and is the least conservative within this class. {This property provides a second minimax interpretation, complementing the near-minimax result in Section~\ref{Secsub:expectation}:} for every feasible $\mathbf r_\varepsilon$,
\[
\sup_{\btheta\in\Theta_\varepsilon(\mathbf r_\varepsilon)}
\left\{h(\varepsilon;\mathbf r_\varepsilon)-\mathrm{FDR}_\infty(\varepsilon;\btheta)\right\}
\leq
\sup_{\btheta\in\Theta_\varepsilon(\mathbf r_\varepsilon)}
\left\{\widetilde h(\varepsilon;\mathbf r_\varepsilon)-\mathrm{FDR}_\infty(\varepsilon;\btheta)\right\}.
\]
In other words, our proposed estimator minimizes the worst-case asymptotic overestimation of the FDR among valid estimators in this class. Together with the asymptotic FDR control established in Section~\ref{subsec:asym:fdr}, {these two minimax properties support our aim of maintaining error control while limiting unnecessary conservativeness and the associated loss of statistical power.}
}
}

{

\section{Extension to partial conjunction testing}\label{Sec:partial:conjunction}

The composite null hypothesis considered so far is rejected when there is evidence that all $K$ individual null hypotheses are false. In some applications, the scientific question concerns whether the signal is present in at least $L$ of the $K$ components, where $2\leq L\leq K$. For example, in replication analysis, one may seek associations that replicate in at least $L$ studies. This question can be formulated through partial conjunction hypotheses, {introduced by \citet{friston2005conjunction} and further studied by \citet{benjamini2008screening} and \citet{wang2022detecting}}.

Recall that each configuration $H_b$ is represented by a binary vector $(i_1,\ldots,i_K)$, where $i_k=1$ indicates that the $k$th individual alternative is true. Let $s(b)=\sum_{k=1}^{K}i_k$ denote the number of nonnull components in configuration $H_b$. The partial conjunction null and its alternative are
\[
\mathbb H_0^{(L)}
=\bigcup_{b:\,s(b)<L}H_b,
\qquad
\mathbb H_a^{(L)}
=\bigcup_{b:\,s(b)\geq L}H_b.
\]
Thus, the null holds when fewer than $L$ components are nonnull, whereas the alternative requires at least $L$ nonnull components. When $L=K$, these hypotheses reduce to $\mathbb H_0$ and $\mathbb H_a$ defined in Section~\ref{Sec:setup}.

We retain the mixture model and distributional assumptions introduced in Section~\ref{Sec:setup}. For a cutoff $0<\varepsilon<1$, consider the rejection region
\[
R_{\geq L,\varepsilon}
=\bigcup_{j=L}^{K}R_{j,\varepsilon}
=\left\{\sum_{k=1}^{K}I(p_k\leq\varepsilon)\geq L\right\}.
\]
This region requires at least $L$ individual p-values to fall below the cutoff. For $L=K$, it coincides with the rejection region $R_{K,\varepsilon}$ used in the preceding sections.

Let $\alpha_\varepsilon^{(L)}$ denote the type I error associated with the rejection region $R_{\geq L,\varepsilon}$ under the partial conjunction null $\mathbb H_0^{(L)}$. As in the preceding sections, we estimate this probability directly using the region counts $N_{j,\varepsilon}$. Our proposed estimator is
\[
\widehat\alpha_{\varepsilon,MO}^{(L)}
=\frac1N\sum_{j=0}^{L-1}
 c_{j,L,K}(\varepsilon)N_{j,\varepsilon},
\]
where
\[
c_{j,L,K}(\varepsilon)
=\frac{\displaystyle\sum_{\ell=0}^{L-j-1}
\binom{K-j}{\ell}(-\varepsilon)^\ell}
{(1-\varepsilon)^{K-j}}-1,
\qquad j=0,\ldots,L-1.
\]
The estimator retains the same structure as the original estimator: it is a weighted linear combination of the counts in regions outside the rejection region. When $L=K$, the coefficients simplify to $c_{j,K,K}(\varepsilon)=-\{-\varepsilon/(1-\varepsilon)\}^{K-j}$, so that $\widehat\alpha_{\varepsilon,MO}^{(K)}=\widehat\alpha_{\varepsilon,MO}$.

For large-scale testing of partial conjunction hypotheses, the total number of rejections at cutoff $\varepsilon$ is $\sum_{j=L}^{K}N_{j,\varepsilon}$. We therefore define the corresponding FDR estimator as $\widehat{\mathrm{FDR}}_N^{(L)}(\varepsilon)=N\widehat\alpha_{\varepsilon,MO}^{(L)}/\{(\sum_{j=L}^{K}N_{j,\varepsilon})\vee1\}$.
Given a target level $\alpha_{FDR}$, we select the cutoff
\[
\widehat\varepsilon_N^{(L)}
=\sup\left(
\left\{0<\varepsilon\leq0.5:
\widehat{\mathrm{FDR}}_N^{(L)}(\varepsilon)
\leq\alpha_{FDR}\right\}
\cup\{0\}
\right).
\]
This procedure reduces to the original MOTCON procedure when $L=K$.

The theoretical properties established in Section~\ref{Sec:theory} extend to partial conjunction testing. Let $\pi_a^{(L)}=\sum_{b:s(b)\geq L}\pi_b$ denote the proportion of partial conjunction alternatives, and let $\pi_0^{(L)}=1-\pi_a^{(L)}$. When $L=K$, these proportions coincide with $\pi_a^*$ and $\pi_0^*$, respectively. Define $\mathbb D_0^{(L)}=\{\mathcal D\in\mathbb D:\pi_a^{(L)}=0\}$ and, for $0<\rho<1$, $\mathbb D_\rho^{(L)}=\{\mathcal D\in\mathbb D:\pi_a^{(L)}=\rho\}$. The following theorem extends the unbiasedness and relative bias results in Section~\ref{Secsub:expectation}.

\begin{theorem}\label{Thm:pc:bias}
Fix $2\leq L\leq K$ and $0<\varepsilon<1$.
\begin{enumerate}
\item[(i)] For every $\mathcal D\in\mathbb D_0^{(L)}$, $E_{\mathcal D}\{\widehat\alpha_{\varepsilon,MO}^{(L)}\}=\alpha_\varepsilon^{(L)}$.
\item[(ii)] For every $0<\rho<1$ and $\mathcal D\in\mathbb D_\rho^{(L)}$, $\{\alpha_\varepsilon^{(L)}-E_{\mathcal D}(\widehat\alpha_{\varepsilon,MO}^{(L)})\}/\alpha_\varepsilon^{(L)}\leq\rho$, with equality if and only if the rejection probability under $\mathbb H_a^{(L)}$ is one.
\item[(iii)] Any bounded estimator $\widetilde\alpha_\varepsilon^{(L)}$ that is unbiased over $\mathbb D_0^{(L)}$ satisfies, for every $0<\rho<1$,
\[
\sup_{\mathcal D\in\mathbb D_\rho^{(L)}}
\frac{\alpha_\varepsilon^{(L)}
-E_{\mathcal D}\!\left(\widetilde\alpha_\varepsilon^{(L)}\right)}
{\alpha_\varepsilon^{(L)}}
\geq
\rho\left[
1-\frac{\Pr\{\operatorname{Bin}(K,\varepsilon)\geq L\}}
{1-(1-\varepsilon)^{K-L+1}}
\right].
\]
\end{enumerate}
\end{theorem}

For fixed $K$ and $L\geq2$, the lower and upper bounds are close for sufficiently small cutoffs, extending the near-minimax property of the original estimator. When $L=K$, the lower bound reduces to $\rho(1-\varepsilon^{K-1})$.

The least conservative property in Section~\ref{subsec:power:issue} also extends to this setting. Using the region probability vector $\mathbf r_\varepsilon$ and the parameter set $\Theta_\varepsilon(\mathbf r_\varepsilon)$ defined there, write
\[
h_L(\varepsilon;\mathbf r_\varepsilon)=\bigl\{\sum_{j=0}^{L-1}c_{j,L,K}(\varepsilon)r_{j,\varepsilon}\bigr\}/\bigl\{\sum_{j=L}^{K}r_{j,\varepsilon}\bigr\}.
\]
Let $\mathrm{FDR}_\infty^{(L)}(\varepsilon;\boldsymbol\theta)$ denote the limiting FDR for the rejection region $R_{\geq L,\varepsilon}$, obtained by dividing the false-rejection probability by the total rejection probability under parameterization $\boldsymbol\theta$.

\begin{theorem}\label{Thm:pc:sharp}
Fix $2\leq L\leq K$ and $0<\varepsilon<1$. For every feasible region probability vector $\mathbf r_\varepsilon$,
\[
\sup_{\boldsymbol\theta\in\Theta_\varepsilon(\mathbf r_\varepsilon)}
\mathrm{FDR}_\infty^{(L)}(\varepsilon;\boldsymbol\theta)
=h_L(\varepsilon;\mathbf r_\varepsilon).
\]
The supremum is attained by a parameterization in $\Theta_\varepsilon(\mathbf r_\varepsilon)$.
\end{theorem}

Consequently, the proposed FDR estimator has the smallest valid probability limit among estimators whose probability limits depend on the underlying parameterization only through $\mathbf r_\varepsilon$. It is therefore least conservative within this class and retains the corresponding minimax interpretation established in Section~\ref{subsec:power:issue}.

Finally, the asymptotic FDR control of the data-driven procedure follows under the corresponding conditions of Section~\ref{subsec:asym:fdr}. For a given limiting mixture distribution, write $h_L(\varepsilon)=h_L(\varepsilon;\mathbf r_\varepsilon)$, and define $\varepsilon_L^*=\sup\{0<\varepsilon\leq0.5:h_L(\varepsilon)\leq\alpha_{FDR}\}$.

\begin{corollary}\label{Cor:pc:fdr}
Under the fixed-configuration asymptotic framework of Section~\ref{subsec:asym:fdr}, suppose that Condition~\ref{Con:depen} holds and that Condition~\ref{Con:h} holds with $h$ and $\varepsilon^*$ replaced by $h_L$ and $\varepsilon_L^*$, respectively. For fixed $K$ and $L$, $\widehat\varepsilon_N^{(L)}\stackrel{p}{\longrightarrow}\varepsilon_L^*$ and $\mathrm{FDR}_N^{\mathrm{data},(L)}(\widehat\varepsilon_N^{(L)})\longrightarrow\mathrm{FDR}_\infty^{(L)}(\varepsilon_L^*)\leq\alpha_{FDR}$.
\end{corollary}

Proofs of these results are provided in the Supplementary Materials. The asymptotic FDR guarantee is established for fixed $K$ and $L$ as $N$ tends to infinity. The applications motivating this work typically involve a small number of individual hypotheses, as illustrated by mediation analysis with $K=2$ and our multi-ancestry analysis with $K=5$. For larger $K$, particularly when $L$ is small relative to $K$, the regions used for estimation may have very small probabilities, requiring a substantially larger $N$ to contain sufficient observations. Therefore, in applications involving a larger $K$ (e.g., $K\geq10$), the proposed method should be used with caution.

}

\section{Simulation studies}\label{Sec:simu}

\subsection{Simulation setup}


We conduct extensive simulations to examine the FDR control and power of various composite null testing methods. Our proposed method, denoted by \texttt{MOTCON}, is compared with several state-of-the-art approaches: the method of \cite{heller2014replicability} (implemented in the R package \texttt{repfdr}), \cite{wang2022detecting} (\texttt{adaFilter}), and \cite{sun2024testing} (\texttt{csmGmm}). These four methods are applicable to the general $K$ dimensional setting and our simulation study primarily focuses on scenarios with $K > 2$. For completeness, we also investigate the special scenarios with $K = 2$, where we additionally compare with \cite{yang2024causal}'s method (a modified version of \cite{liu2022large}, implemented as \texttt{mDACT}) and \cite{dai2022multiple}'s approach (\texttt{HDMT}). { ~\cite{dickhaus2026procedure}' method is not included in the simulation comparisons because we could not locate a publicly available implementation at the time of this study.}

In our simulations, each individual $p$-value $p_k$ is obtained from a two-sided test based on the $z$-score $Z_k\sim N(\beta_k,1)$, where $k=1,\ldots,K$. Under an individual null hypothesis, we set $\beta_k=0$. For non-null components, we generate $\beta_k$ from $N(s_k\mu_0,0.25)$ under the composite null and $N(s_k\mu_a,0.25)$ under the composite alternative, where the signs $s_k$ independently equal $\pm1$ with equal probability. We allow these two signal strengths to differ, considering both $\mu_0=\mu_a=\mu$ and $(\mu_0,\mu_a)=(\mu,\mu+0.3)$. We vary $\mu>0$ to assess FDR and power and specify the choice of $(\mu_0,\mu_a)$ for each setting.

Let $r_j$ denote the proportion of $p$-value vectors containing exactly $j$ non-null components, for $j=0,\ldots,K$. Each $r_j$ is the combined proportion of all $\binom{K}{j}$ configurations with exactly $j$ non-null components, and these configurations are assigned equal proportions. We vary the mixture proportions $r_j$ to investigate their effects on the performance of the competing methods. A total of $N$ independent $p$-value vectors are generated in each replication, with $N\in\{10^4,10^5,10^6\}$ representing different data scales.

In each simulation setting, we evaluate the empirical FDR and power based on 1,000 replications for all methods except \texttt{csmGmm}. Due to its computational intensity (see Section~\ref{Subsec:compu}),  \texttt{csmGmm} is executed with only 100 replications. The empirical FDR is computed as the average proportion of false discoveries among all declared discoveries across the 1,000 replications. The empirical power is the average proportion of the true signals that are identified as significant. For \texttt{MOTCON}, we determine the rejection cutoff using~\eqref{eq:crival} with $\alpha_{FDR}$. For \texttt{adaFilter}, \texttt{mDACT} and \texttt{HDMT}, the BH procedure~\citep{benjamini1995controlling} is used to control the FDR. The \texttt{repfdr} and \texttt{csmGmm} are Bayesian methods and utilize local false discovery rates. Throughout the simulations, the nominal FDR is 0.05.

\begin{figure}[!h]
  \centering
  \includegraphics[width=0.88\textwidth]{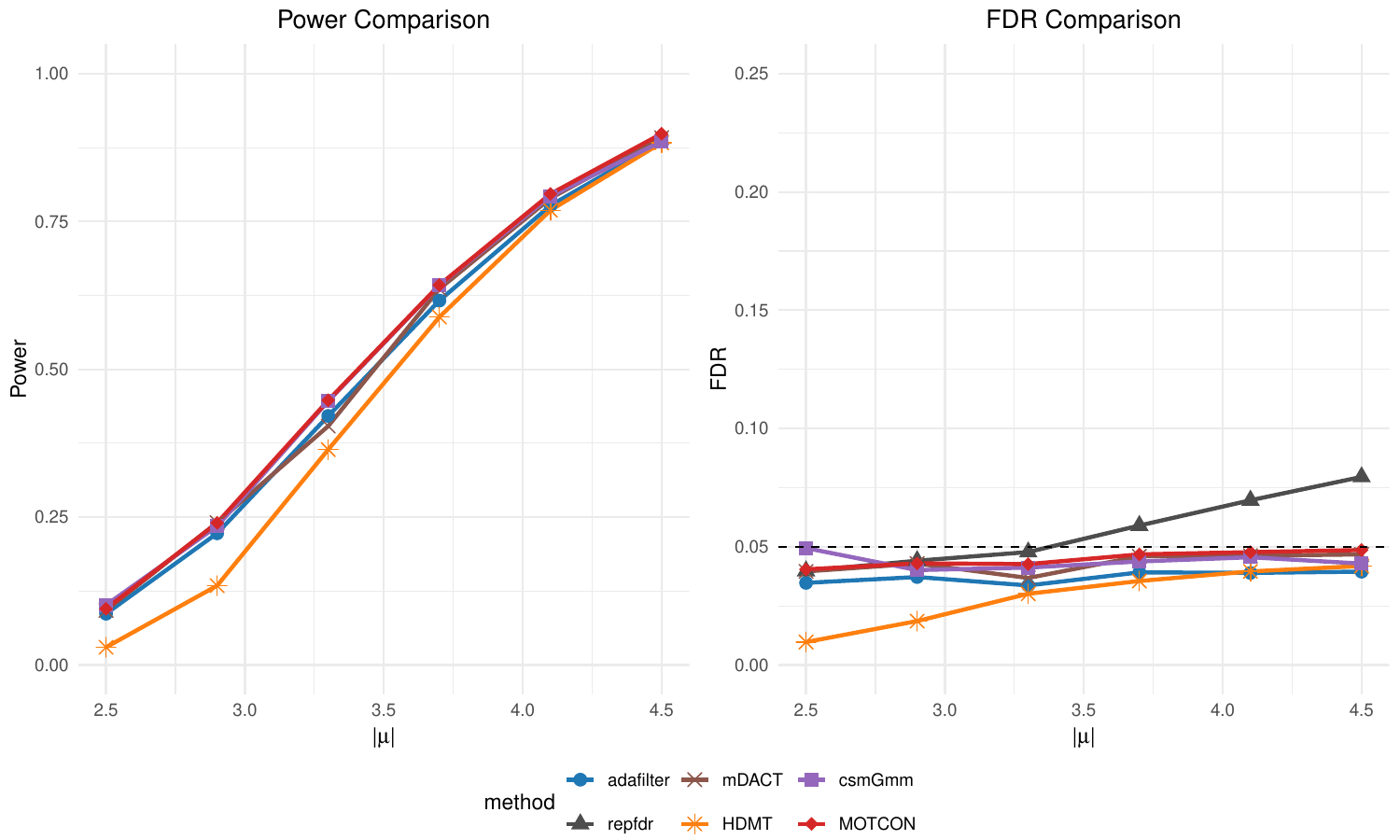}
  \caption{Comparison of the empirical power and FDR of different methods when $K=2$ and $N = 10,000$. The $x$-axis $|\mu|$ represents the signal strength{, and $\mu_0=\mu_a=\mu$.} The proportion parameters in this simulation setting are $r_0 = 0.93, r_1 = 0.06$ and $r_2 = 0.01$. The nominal FDR is 0.05.}
  \label{plot:K2:main}
\end{figure}

We first provide the simulation results for $K = 2$. Figure~\ref{plot:K2:main} displays the results in a sparse setting (i.e., $r_0$ is large) where $r_0 = 0.93, r_1 = 0.06$ and $r_2 = 0.01$. The \texttt{repfdr} has inflated FDR when the signal strength $|\mu|$ is large. This aligns with previous reports about \texttt{repfdr}~\citep{wang2022detecting,sun2024testing}. All the other methods maintain FDR control at the nominal level. In power comparison, since \texttt{repfdr} fails to control the FDR,  its calibrated power is invalid and is therefore excluded. Our method \texttt{MOTCON} demonstrates comparable performance to \texttt{csmGmm}, with both achieving the highest power among all methods. In contrast, \texttt{HDMT} shows reduced power for weak signals.  The \texttt{adaFilter} and \texttt{mDACT} are slightly less powerful than \texttt{MOTCON} and \texttt{csmGmm}. However, \texttt{mDACT} and \texttt{HDMT} are not applicable when $K>2$. 


As our proposed method targets the general $K$-dimensional setting, our simulation studies primarily focus on scenarios with $K > 2$. Similar to the settings with $K = 2$, \texttt{repfdr} does not always control the FDR across different settings when $K > 2$, as shown in Supplemental Figures 1 and 2. Hence, its power is not comparable with the other methods and we exclude it from further comparison. Since \texttt{csmGmm} becomes computationally prohibitive when $K >2$ (see Section~\ref{Subsec:compu}), we only report several results for \texttt{csmGmm} in the Supplemental Figures 3 and 4 and omit it from subsequent comparisons. Consequently, our primary comparison is with \texttt{adaFilter}.

\begin{figure}[p]
  \centering
  \includegraphics[width=0.88\textwidth]{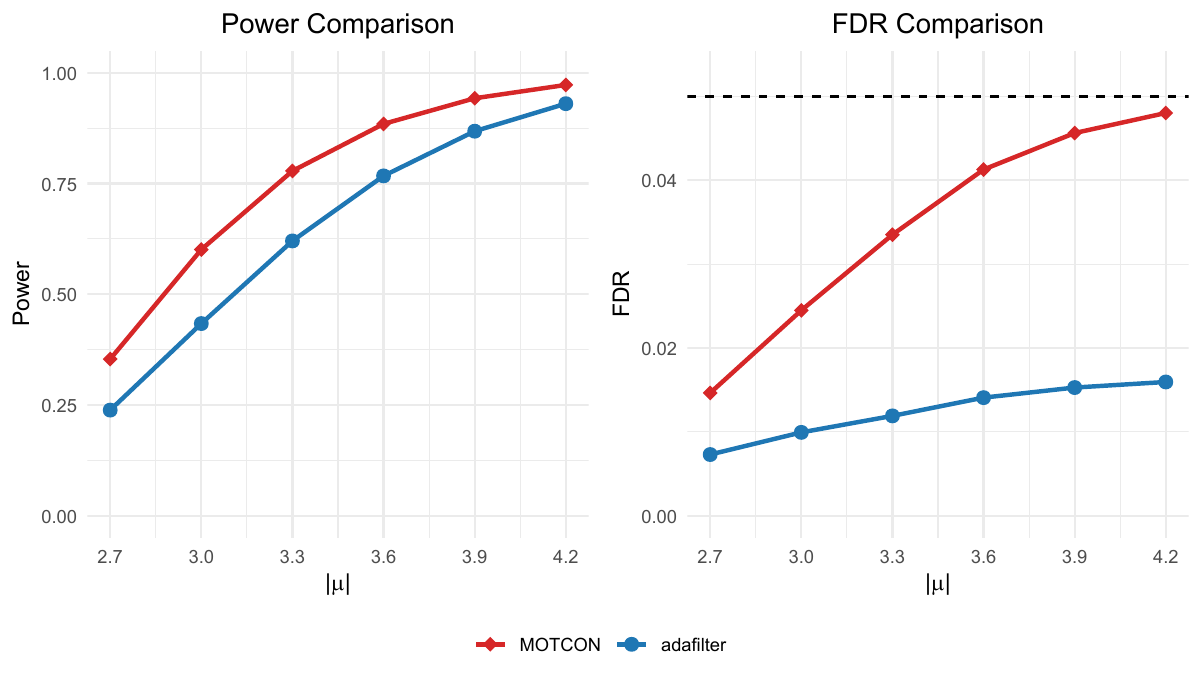}
  \caption{ Comparison of the empirical power and FDR of adafilter and our method \texttt{MOTCON} when $K=4$ and $N = 100,000$. The $x$-axis $|\mu|$ represents the signal strength{, and $\mu_0=\mu$, $\mu_a=\mu+0.3$.} The proportion parameters in this simulation setting are $r_0 = 0.965, r_1 = 0.01, r_2 = 0.01, r_3 = 0.005$ and $r_4 = 0.01$. The nominal FDR is 0.05.}
  \label{plot:K4:1:main}

  \vspace{14pt}
  \includegraphics[width=0.88\textwidth]{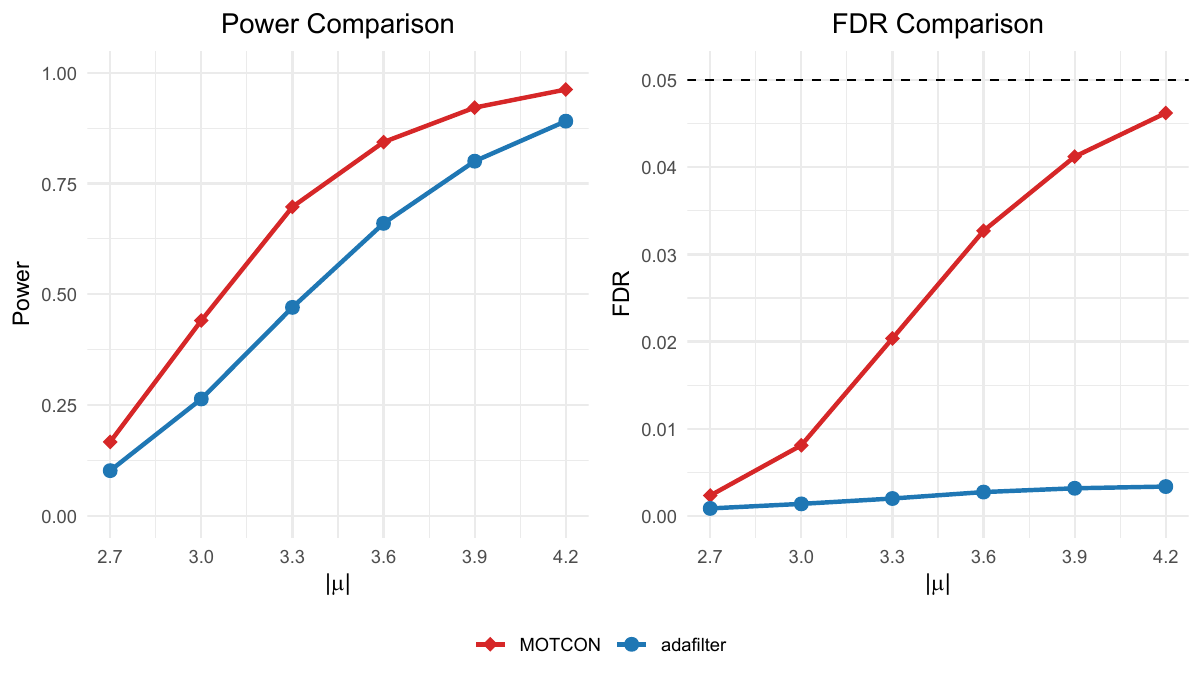}
  \caption{Comparison of the empirical power and FDR of adafilter and our method \texttt{MOTCON} when $K=4$ and $N = 100,000$. The $x$-axis $|\mu|$ represents the signal strength{, and $\mu_0=\mu_a=\mu$.} The proportion parameters in this simulation setting are $r_0 = 0.93, r_1 = 0.04, r_2 = 0.02, r_3 = 0$ and $r_4 = 0.01$. The nominal FDR is 0.05.}
  \label{plot:K4:2:main}
\end{figure}

Figures~\ref{plot:K4:1:main}--\ref{plot:K4:2:main} present the comparisons of FDR control and statistical power between \texttt{MOTCON} and \texttt{adaFilter} under two settings with $L= K =4$. Additional simulation results under other settings are provided in Supplemental Figures 5-12.
 Our method \texttt{MOTCON} demonstrates superior FDR control, with empirical FDR levels consistently closer to the nominal level than those of \texttt{adaFilter}.  Therefore, \texttt{MOTCON} maintains higher power than \texttt{adaFilter} across all levels of signal strength. As established in Section~\ref{subsec:power:issue}, our proposed FDR estimator has a minimax property that limits unnecessary conservativeness while maintaining validity. In these simulations, the empirical FDR of \texttt{MOTCON} approaches the nominal level as the signal strength increases. In contrast, \texttt{adaFilter} remains substantially conservative even under strong signal strength.

We additionally evaluate the partial conjunction extension with $K=4$ and $L=2,3$, using the same simulation settings as in Figures~\ref{plot:K4:1:main}--\ref{plot:K4:2:main} except for $L$. The results, presented in Supplemental Figures~13--16, show similar patterns to those observed in the preceding simulations.

\subsection{Computation time}\label{Subsec:compu}
We compare the computation time of different methods at different values of $K$ (i.e., the number of hypotheses in the composite test) and $N$ (i.e., the number of composite tests).
The computations were carried out on a desktop with 2.5 GHz Intel i7-10700F CPU and 16 GB memory.

Table~\ref{tab:time} displays the computation times in seconds for each method. We can see that the computation of our method \texttt{MOTCON} is super fast due to its simplicity. In all the scenarios considered here, \texttt{MOTCON} can be done within one second. Although slightly slower, \texttt{adafilter} and \texttt{repfdr} remain computationally scalable for a large $N$, particularly when $K \geq 3$. The computational cost of \texttt{csmGmm} increases dramatically with $K$ or $N$, limiting its applicability to large-scale analysis. Notably, even for $K=3$, \texttt{csmGmm} exhibits prohibitively long runtimes, as acknowledged in its original publication~\citep[Supplementary table 2]{sun2024testing}.

\begin{table}[!htbp]
  \centering
  \caption{Computation time in seconds for a single run of each method}
    \begin{tabular}{cccccc}
    \toprule
          & N     & MOTCON   & adafilter & repfdr & csmGmm \\ \midrule
    \multirow{3}[0]{*}{K=2} & 10,000 & 0.004  & 0.423  & 0.731  & 6.039  \\
          & 100,000 & 0.029  & 4.611  & 0.873  & 35.941  \\
          & 1,000,000 & 0.470  & 47.479  & 2.511  & 309.785  \\ \hline
    \multirow{3}[0]{*}{K=3} & 10,000 & 0.004  & 0.458  & 0.883  & 83.316  \\
          & 100,000 & 0.051  & 4.977  & 1.044  & 473.374  \\
          & 1,000,000 & 0.562  & 48.059  & 3.775  & $>$3600 \\ \hline
    \multirow{3}[0]{*}{K=4} & 10,000 & 0.005  & 0.507  & 0.998  & 327.187  \\
          & 100,000 & 0.066  & 5.325  & 1.327  & $>$3600 \\
          & 1,000,000 & 0.790  & 48.675  & 5.624  & $>$3600 \\ \bottomrule
    \end{tabular}%
  \label{tab:time}%
\end{table}

\section{Real data analysis}\label{Sec:realdata}

{High-density lipoprotein cholesterol (HDL), low-density lipoprotein cholesterol (LDL), triglycerides (TG), and total cholesterol (TC) are blood lipid traits relevant to cardiovascular health. Genome-wide association studies (GWAS) have been conducted by the Global Lipids Genetics Consortium (GLGC) to identify SNPs associated with these traits~\citep{graham2021power}. Ancestry-specific summary statistics from these analyses are publicly available at \url{https://csg.sph.umich.edu/willer/public/glgc-lipids2021/}. In this study, we use these summary statistics to perform a multi-ancestry replication analysis aimed at identifying SNP-trait associations that are consistently replicated across all $K=5$ ancestry groups (i.e. $L=K=5$): African/African American, East Asian, European, Hispanic, and South Asian. The four phenotypes analyzed are HDL, LDL, TG, and TC.}

We apply our method \texttt{MOTCON} and \texttt{adaFilter} to this multi-ancestry replication analysis. We focus on common SNPs with minor allele frequency (MAF) greater than or equal to 0.05 in every ancestry group and use the p-values provided by GLGC. As demonstrated in Section~\ref{Subsec:compu}, \texttt{csmGmm} is computationally prohibitive for analyses of this scale and is therefore excluded. We also attempted to apply \texttt{repfdr}, but encountered numerical errors and persistent density-fitting warnings, so we exclude it from the comparison. The nominal FDR is set at 0.05.

{Table~\ref{tab:multi:ancestry} displays the number of SNPs analyzed and the number of significant SNPs identified by each method. \texttt{MOTCON} identifies more significant SNPs than \texttt{adaFilter} for all four phenotypes, with relative increases ranging from 17.2\% to 19.5\%. In each analysis, all SNPs identified by \texttt{adaFilter} are also identified by \texttt{MOTCON}, since both methods use the same form of rejection region, $R_{K,\varepsilon}$, and differ only in the choice of critical value $\varepsilon$.}

\begin{table}[!htbp]
  \centering
  \caption{Numbers of SNPs analyzed and significant SNPs identified in the multi-ancestry replication analysis of lipid traits using GLGC summary statistics at nominal FDR 0.05. Associations are required to replicate across all $K=5$ ancestry groups.}
  \label{tab:multi:ancestry}
  \begin{tabular}{lrrrr}
    \toprule
    Phenotype & SNPs analyzed & MOTCON & adaFilter & Relative increase \\
    \midrule
    HDL   & 2,623,804 & 2,066 & 1,729 & 19.5\% \\
    LDL   & 2,631,569 & 1,075 &   908 & 18.4\% \\
    TG    & 2,622,125 & 1,694 & 1,446 & 17.2\% \\
    TC    & 2,622,863 & 1,699 & 1,436 & 18.3\% \\
    \bottomrule
  \end{tabular}
\end{table}

{We also provide in Supplemental Table~1 a subset of SNPs identified as significant by \texttt{MOTCON} but missed by \texttt{adaFilter}. For each SNP in this table, \texttt{adaFilter} identifies no significant SNP within a $\pm 1$ Mb window for the same phenotype. These results show that \texttt{MOTCON} identifies associations in additional genomic regions. For example, the HDL-associated SNPs rs174572 and rs174573 on chromosome 11 reside within intronic regions of the FADS2 gene (fatty acid desaturase 2). FADS2 encodes a fatty acid desaturase required for the biosynthesis of long-chain polyunsaturated fatty acids, and genetic variation at the FADS1--FADS2 locus has been associated with circulating fatty acid composition and plasma lipid levels, including HDL cholesterol~\citep{tanaka2009genome,kathiresan2009common}.}

\section{Discussion}

In this work, we address the problem of testing a large number of composite null hypotheses in a general setting with $K\geq2$. Our contributions are twofold. Methodologically, we propose a simple type I error estimator that avoids fitting a high-dimensional mixture model and enables FDR control without separately estimating the proportion of true null hypotheses. Our main theoretical contribution is the establishment of two minimax optimality properties that characterize the extent of conservativeness. Much of the existing literature focuses on establishing FDR control, with less attention to how conservative a valid procedure may be. Our minimax results, established within specific classes of estimators and parameterizations, provide a step toward understanding the limits of reducing conservativeness while maintaining validity. { We further extend the proposed method and its theoretical guarantees to partial conjunction testing. }


Note that placing additional restrictions on the distribution of the p-value vector $\mathcal{D}$ effectively corresponds to restricting the class $\mathbb{D}$. In this work, we establish the theoretical properties of our method over the full class $\mathbb{D}$ defined in Section~\ref{Sec:setup}, without specifying parametric forms for $\mathcal{F}_{k,b}$ under the individual alternatives. In many applications, it may be reasonable to impose additional restrictions on $\mathcal{F}_{k,b}$, thereby narrowing the focus to a more specific subclass of $\mathbb{D}$. Such restrictions may offer opportunities to construct more powerful testing procedures. Hence, a promising direction for future research is to investigate composite null testing under additional application-specific assumptions on $\mathcal{D}$ and to develop methods that can further improve power while maintaining valid error control.

\section*{Supplementary materials}
{The Supplementary Materials provide proofs of the theoretical results, implementation details and finite-sample considerations, additional simulation settings and results, and additional results for the multi-ancestry lipid analysis.}

\bibliographystyle{chicago}
\bibliography{paper-ref}

\end{document}